\documentclass[twocolumn]{aastex701}

\usepackage{amsfonts}
\usepackage{amsmath}
\usepackage{amssymb}
\usepackage{booktabs}
\usepackage{cancel}
\usepackage{color}
\usepackage{epsfig}
\usepackage{epstopdf}
\usepackage{float}
\usepackage{graphicx}
\usepackage{hyperref}
\usepackage{mathrsfs}
\usepackage{multirow}
\usepackage{natbib}
\usepackage{newtxtext}
\usepackage{newtxmath}
\usepackage{subfigure}
\usepackage{ulem}
\usepackage{xcolor}
\usepackage{etoolbox}

\hypersetup{colorlinks=true, linkcolor=blue, citecolor=blue, urlcolor=blue}

\begin{document}

\title{Probing Planets Around Fast Radio Burst Sources through Diffraction}

\author[0009-0009-7749-8998]{Yu-Chen Huang}
\affiliation{Department of Astronomy, School of Physical Sciences, University of Science and Technology of China, Hefei 230026, China}
\affiliation{School of Astronomy and Space Science, University of Science and Technology of China, Hefei 230026, China}
\email[show]{ychuang@mail.ustc.edu.cn}

\author[0000-0003-2366-219X]{Song-Bo Zhang}
\affiliation{Purple Mountain Observatory, Chinese Academy of Sciences, Nanjing 210023, China}
\email[]{}

\author[0000-0002-7835-8585]{Zi-Gao Dai}
\affiliation{Department of Astronomy, School of Physical Sciences, University of Science and Technology of China, Hefei 230026, China}
\affiliation{School of Astronomy and Space Science, University of Science and Technology of China, Hefei 230026, China}
\email[show]{daizg@ustc.edu.cn}

\begin{abstract}

Fast radio bursts (FRBs) are extragalactic coherent radio transients with very small emission sizes, which make them excellent probes of wave-optics phenomena during propagation. In this work, we investigate the diffraction of an FRB signal by an opaque object along the line of sight and demonstrate that this wave-optics effect can be sensitive to planets at AU-scale distances from the FRB source. An FRB occulted by a planet would be invisible in the geometric-optics picture. However, in the wave-optics regime, diffraction can allow the signal to remain detectable and produce highly periodic spectral fringes with a constant frequency spacing. As the planet orbits its host, the fringe spacing is expected to vary with the orbital phase, which provides a distinctive signature that can be used to identify planetary occultations and distinguish them from other mechanisms of spectral modulation. We also discuss how to infer the size of the planet and the orbital radius from the observed fringes. For this diffraction signature to be observable, the FRB emission region must be sufficiently compact, potentially pointing to an emission site well within the magnetosphere of a neutron star. Although such events are expected to be rare, their detection in the future could provide valuable insights into the formation and evolutionary history of FRB progenitors.

\end{abstract}


\section{Introduction}

Fast radio bursts (FRBs) are bright, millisecond-duration radio transients of astrophysical origin, first discovered in 2007 \citep{Lorimer2007}. Owing to their intrinsically high luminosities, the vast majority of detected FRBs are of extragalactic origin and lie at cosmological distances. As radio signals propagating through the intervening medium, FRBs are susceptible to various propagation effects caused by plasma and matter along the line of sight. These properties make FRBs good probes of the intervening medium and a wide range of extragalactic astrophysical processes \citep[see reviews by][]{Cordes2019,Petroff2019,Lyubarsky2021,Xiao2021,Zhang2023,Wu2024a}.

The origin of FRBs remains poorly understood, although neutron stars are widely considered as promising progenitors. In 2020, a Galactic magnetar (a neutron star with an extremely strong magnetic field) produced a bright FRB-like event, providing compelling observational support for this scenario \citep{Bochenek2020,CHIME/FRBCollaboration2020,Lin2020}. If FRBs originate from neutron stars, their emission regions are naturally expected to be compact. Together with the coherent nature of their radio emission, this property makes wave-optics effects especially important in describing the propagation of FRB signals.

Wave-optics effects associated with FRBs have been studied in several contexts. For example, propagation through intervening turbulent plasma can produce scintillation through interference between multiple propagation paths \citep[e.g.,][]{Rickett1990,Narayan1992,Main2022,Wu2024}. Similarly, localized plasma density structures can act as lenses, introducing spatially varying phase shifts that modify the propagation of radio waves and potentially give rise to focusing and interference effects \citep[e.g.,][]{Jow2021,Feldbrugge2023,Beniamini2026}. Gravitational lensing provides another setting in which wave-optics effects can become important, as interference between waves propagating along different paths can produce frequency-dependent magnification \citep[e.g.,][]{Jow2020,Katz2020,Leung2025}. Despite their different physical origins, these phenomena share a common mechanism: additional intervening media, such as plasma or gravitational fields, are required to induce different phase accumulations along different propagation paths. These waves, carrying different phase shifts, are then superposed, producing interference that reshapes the observed FRB signal. However, wave-optics effects are not limited merely to such propagation-induced phase variations. They can also occur through a direct occultation by an opaque object of an appropriate size along the propagation path. By blocking part of the Fresnel zone, the opaque object can modify the wave field beyond it and produce interference and diffraction \citep{Lipson2010}. Despite being a fundamental, textbook-level wave phenomenon, this mechanism has received relatively little attention in the context of FRBs.

By contrast, diffraction effects caused by the occultation of background sources by nearby Solar System objects have been extensively studied. In early theoretical work, \cite{Roques1987} developed a framework for calculating diffraction light curves during stellar occultations by objects of various shapes. It was further proposed that this mechanism could be used to probe kilometer-scale objects in the Kuiper Belt and the Oort Cloud \citep{Roques2000,Cooray2003,Nihei2007}, as these objects are generally too faint to be detected through direct observations. Subsequent studies reported several candidate objects detected using this technique \citep{Roques2006,Schlichting2009,Arimatsu2019}. Diffraction in stellar occultations has also been applied to the study of a variety of Solar System bodies, ranging from asteroids to larger objects such as Pluto and Triton \citep{Lehtinen2016,Harju2018,Arimatsu2024,Sicardy2026,Tanga2026}. Analysis of the diffraction pattern allows the reconstruction of the projected silhouette of the occulting object \citep{Trahan2014}, while also providing constraints on the angular sizes of the background sources \citep{Benbow2019}.

If such an effect operates in FRBs, a planetary companion could be a plausible candidate for the intervening opaque object. There are several reasons to consider this scenario in the context of FRBs. First, nearly all confirmed exoplanets discovered to date are within the Milky Way \citep{Christiansen2025}, with only one possible extragalactic planet candidate reported in the literature \citep{DiStefano2021}. Searching for planets at nonzero cosmological redshifts could therefore provide a new avenue for investigating planetary populations and their evolution beyond the local Universe. Second, the origin of FRBs remains an open question. On the one hand, some theoretical models suggest that FRBs may be produced by the impact of external bodies, such as asteroids or debris from a tidally disrupted planet, onto a neutron star \citep{Geng2015,Dai2016,Bagchi2017,Smallwood2019,Dai2020,Dai2020a,Mottez2020,Deng2024,Pham2024}. On the other hand, the presence of a planetary companion around an FRB source, potentially a neutron star, could provide valuable clues to the formation and evolutionary history of the central object. Third, the diffraction pattern induced by an intervening opaque object could be used to constrain the size of the FRB emission region. Recently, an upper limit of $3\times10^4\text{ km}$ on the transverse size of the observed emission region was obtained through interstellar scintillation \citep{Kumar2024,Nimmo2025}. A planetary companion could potentially provide a tighter constraint because of its proximity to the FRB source.

\begin{figure*}
	\centering
	\includegraphics[width=1\textwidth]{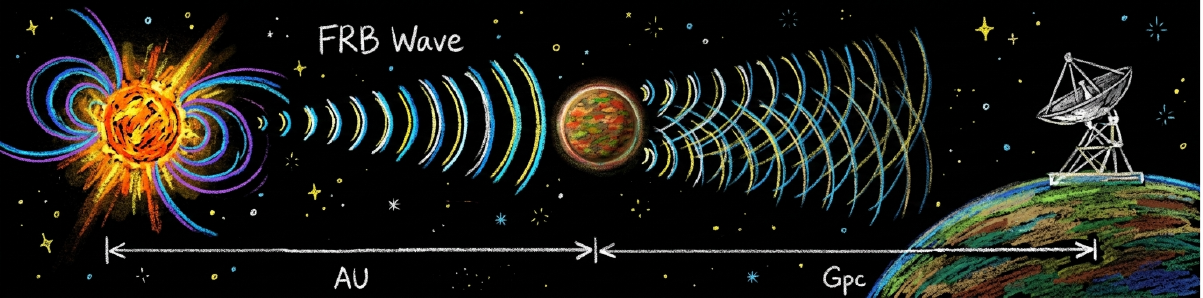}
	\caption{Schematic illustration of the occultation of an FRB by a planet. The FRB wave is emitted by its source, likely a neutron star, and diffracts around the occulting planet and propagates into the shadow region, forming a characteristic diffraction pattern that is eventually observed by a telescope on Earth.}
	\label{physpicture}
\end{figure*}

We perform a simple order-of-magnitude estimate: consider a planet located at a distance of order 1 AU from an FRB source (likely a neutron star, as discussed above). For radio waves at GHz frequencies, the corresponding Fresnel scale
\begin{equation}
	r_F\equiv\sqrt{\frac{\lambda D_\text{eff}}{2\pi}}\approx0.013R_\oplus\left(\frac{\nu}{\text{GHz}}\right)^{-1/2}\left(\frac{D_\text{eff}}{\text{AU}}\right)^{1/2},
	\label{fresnelscale}
\end{equation}
where $\lambda$ is the wavelength, $R_\oplus\approx6.4\times10^8\text{ cm}$ is the Earth's radius, and $D_\text{eff}$ is the effective distance, which is primarily determined by the separation between the planet and its host FRB source. This length scale is already comparable to the sizes of some relatively large asteroids. As we demonstrate below, under realistic FRB observing conditions (e.g., the narrow bandwidths of FRBs and finite frequency resolution), the characteristic spatial scale to which diffraction is most sensitive shifts upward by one to two orders of magnitude. This scale then falls within the typical size range of some planets. Figure \ref{physpicture} illustrates the diffraction of an FRB wave during occultation by a planet. Unlike near-Earth asteroid occultations of steady background sources, the diffraction light curves of FRB occultation events are almost impossible to record, as individual bursts typically last only a few milliseconds. Even for repeating FRBs, their sporadic emission and intrinsic burst-to-burst intensity variations make it difficult to reconstruct such light curves. Nevertheless, high-resolution spectral observations can compensate for this limitation. As shown by Equation (\ref{fresnelscale}), the Fresnel scale is chromatic, implying that intensity variations can be observed across different frequency channels even within a single instantaneous time slice \citep[as also discussed by][]{Jow2020}.

Motivated by this method, we investigate diffraction during occultation as a potential probe of extragalactic planets around FRB sources. The paper is organized as follows. In Section \ref{diffmodel}, we introduce the diffraction model. In Section \ref{spectralfringes}, we show that diffraction of FRB signals during occultation produces periodic fringes in the spectrum. We then examine how planetary parameters affect the fringe spacing, a key observable throughout this work. In Section \ref{extendsource}, we investigate how the extended nature of the source affects the visibility of spectral fringes and derive constraints on the apparent size of the FRB emission region. In Section \ref{paraestimate}, we explore how the planet's size and orbital parameters can be inferred from the fringe spacing. In Section \ref{simulated}, we simulate FRB signals undergoing diffraction and illustrate how spectral periodicity can be recovered from the simulated signals. Finally, we present the discussion and conclusion in Sections \ref{discussion} and \ref{conclusion}, respectively.

\section{Diffraction Model}\label{diffmodel}

\begin{figure*}
	\centering
	\includegraphics[width=1\textwidth]{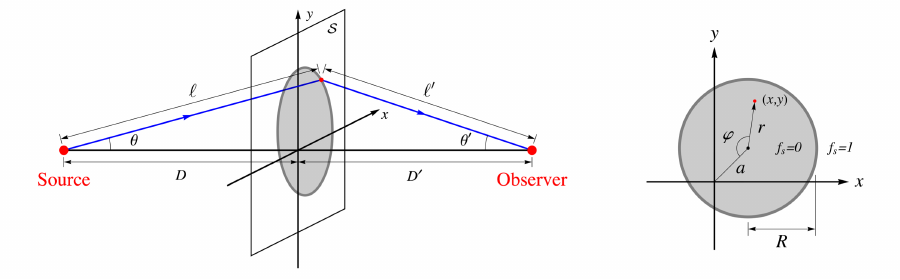}
	\caption{Geometry of the circular opaque disk diffraction model, abstracted from the occultation scenario illustrated in Figure \ref{physpicture}. The gray circular region represents the planet that blocks the incident FRB radiation. The blue line with an arrow illustrates one of the propagation paths considered in the diffraction calculation. The relevant geometric quantities are labeled in the figure. The right panel shows the planetary plane, on which the transmission function $f_s$ is defined.}
	\label{coordinatesys}
\end{figure*}

We consider a planet orbiting an FRB source at an orbital distance of the order of $1\text{ AU}$. As an FRB signal propagates toward a telescope on Earth, it may pass close to the planet, resulting in an occultation event. For simplicity, we first model the planet as a perfectly opaque sphere and the FRB source as an ideal point source. Under these assumptions, the diffraction problem reduces to the classical case of diffraction by a circular opaque disk, as illustrated in Figure \ref{coordinatesys}. The Fresnel-Kirchhoff diffraction formula is given by \citep{Roques1987,Lipson2010}
\begin{equation}
	\psi=\frac{a_s}{i\lambda}\int_\mathcal{S}\frac{f_s}{\ell \ell^\prime}\exp{\left[i\frac{\omega}{c}\left(\ell+\ell^\prime\right)\right]}\left(\frac{\cos{\theta}+\cos{\theta^\prime}}{2}\right)dS,
	\label{kirchhoff}
\end{equation}
where $a_s$ characterizes the initial amplitude of the source, $\omega$ is the angular frequency, $f_s$ is the transmission function defined in the planetary plane $\mathcal{S}$, and $dS$ is the surface element on this plane. The remaining quantities are defined in Figure \ref{coordinatesys}. Physically, Equation (\ref{kirchhoff}) describes how the incident wave propagates to the planetary plane, where each point acts as a secondary source. These secondary waves propagate toward the observer and coherently superpose to form the observed wave field.

Since the characteristic size of a planet is much smaller than 1 AU, the paraxial approximation applies well. We can therefore write
\begin{equation}
	\ell\approx D+\frac{x^2+y^2}{2D},\quad 
	\ell^\prime\approx D^\prime+\frac{x^2+y^2}{2D^\prime},\quad
	\frac{\cos{\theta}+\cos{\theta^\prime}}{2}\approx1.
\end{equation}
Under these approximations, Equation (\ref{kirchhoff}) reduces to
\begin{equation}
	\psi\approx\frac{\psi_0}{2\pi i}\int_\mathcal{S} f_s
	\exp{\left[\frac{i}{2}\left(\tilde{x}^2+\tilde{y}^2\right)\right]}
	d\tilde{x}d\tilde{y},
	\label{simpsi}
\end{equation}
where
\begin{equation}
	\psi_0=\frac{a_s}{D+D^\prime}\exp{\left[i\frac{\omega}{c}\left(D+D^\prime\right)\right]}
\end{equation}
is the wave amplitude at the observer in the absence of occultation. The tilde denotes a dimensionless coordinate which is normalized by the Fresnel scale; for example, $\tilde{x}=x/r_F$ and $\tilde{y}=y/r_F$. The Fresnel scale is defined as
\begin{equation}
	r_F\equiv\sqrt{\frac{\lambda D_\text{eff}}{2\pi}},\quad
	D_\text{eff}=\frac{DD^\prime}{D+D^\prime}\approx D,
\end{equation}
where the approximation follows from $D\ll D^\prime$. Thus, the Fresnel scale is primarily determined by the separation between the planet and the FRB source, as discussed in Equation (\ref{fresnelscale}). For convenience, we will use $D$ in place of $D_\text{eff}$ throughout the remainder of this paper. Setting the transmission function $f_s=1$ over the entire planetary plane and integrating Equation (\ref{simpsi}) yields $\psi=\psi_0$.

In addition to the planetary radius, another important geometric parameter is the impact distance $a$, defined as the perpendicular distance between the center of the planet and the source-observer line, as illustrated in the right panel of Figure \ref{coordinatesys}. In terms of the polar coordinates $(r,\varphi)$ centered on the disk, we have
\begin{equation}
	x^2+y^2=a^2+r^2-2ar\cos{\varphi}.
	\label{cosinerule}
\end{equation}
This coordinate transformation allows us to conveniently define the transmission function $f_s$ for an opaque disk as
\begin{equation}
	f_s=
	\begin{cases}
		0, & r \le R \\
		1, & r>R
	\end{cases}.
\end{equation}
Substituting this expression and Equation (\ref{cosinerule}) into Equation (\ref{simpsi}), we can further simplify the diffraction integral to
\begin{equation}
	\psi=\frac{\psi_0}{i}\exp{\left(\frac{i}{2}\tilde{a}^2\right)}\int_{\tilde{R}}^\infty \exp{\left(\frac{i}{2}\tilde{r}^2\right)}J_0\left(\tilde{a}\tilde{r}\right)\tilde{r}d\tilde{r}.
	\label{geneint}
\end{equation}
The magnification of intensity measured by the observer is given by
\begin{equation}
	F\equiv \frac{I}{I_0}=\left(\frac{\psi}{\psi_0}\right)^* \left(\frac{\psi}{\psi_0}\right),\quad I=\psi^* \psi,\quad I_0=\psi^*_0 \psi_0,
	\label{intensity}
\end{equation}
where $\psi^*$ denotes the complex conjugate of $\psi$. By numerically integrating Equation (\ref{geneint}), we can obtain the magnification as a function of $\tilde{a}$ and $\tilde{R}$. Since both dimensionless parameters depend on frequency through the Fresnel scale, the magnification $F$ is also frequency-dependent.

A more general treatment should also incorporate the gravitational lensing effect of the planet with mass $m$. In addition to diffraction by the planet, its gravitational field introduces an additional phase shift into the propagating wave. We model the gravitational field of the planet using the point-mass thin-lens approximation, while treating its physical surface as an opaque disk. With these considerations, Equation (\ref{geneint}) is modified to \citep{Nakamura1999,Leung2025}
\begin{equation}
	\frac{\psi}{\psi_0}\propto\int_{\tilde{R}}^\infty \exp{\left[i\left(\frac{1}{2}\tilde{r}^2-\tilde{R}_E^2\ln{\tilde{r}}\right)\right]}J_0\left(\tilde{a}\tilde{r}\right)\tilde{r}d\tilde{r},
	\label{diffgravles}
\end{equation}
where
\begin{equation}
	R_E\equiv\sqrt{\frac{4GmD}{c^2}}\approx5.2\times10^6\text{ cm}\left(\frac{m}{M_\oplus}\right)^{1/2}\left(\frac{D}{\text{AU}}\right)^{1/2}
\end{equation}
is the Einstein radius, defined as the physical radius of the Einstein ring in the lens plane when the source, lens, and observer are aligned. Here, $M_\oplus\approx6.0\times10^{27}\text{ g}$ denotes to the mass of the Earth. In Equation (\ref{diffgravles}), we have omitted the overall exponential prefactor for simplicity. This prefactor depends on the choice of the zero point of the gravitational potential and contributes only a constant phase, which does not change the observed intensity. As we will show below, the gravitational lensing effect is negligible for a planet at an orbital distance of order AU. Throughout this work, we use the term \textit{diffraction} to refer to the wave diffraction caused by the planetary occultation, while \textit{gravitational lensing} refers specifically to the additional phase modulation induced by the gravitational field.

\section{Spectral Fringes}\label{spectralfringes}

\subsection{Semi-Analytical Results}\label{sar}

In this section, we derive several semi-analytical results for the diffraction integral (\ref{diffgravles}) and demonstrate that it produces periodic fringes in the spectrum of the FRB signal.

\subsubsection{The case of $a \ll R$}

We first evaluate the integral using the Sommerfeld approximation (see Appendix \ref{intapp}). To this end, we define $f(\tilde{r})=\tilde{r}J_0(\tilde{a}\tilde{r})$ and $g(\tilde{r})=\tilde{r}^2/2-\tilde{R}_E^2\ln{\tilde{r}}$. The Sommerfeld approximation requires two conditions to be satisfied. The first is that $g^\prime(\tilde{r})\neq0$ throughout the integration domain. The equation $g^\prime(\tilde{r})=0$ has a root at $\tilde{r}=\tilde{R}_E$. For a planet, we have
\begin{equation}
	\frac{\tilde{R}_E}{\tilde{R}}\approx8.1\times10^{-3}\left(\frac{m}{M_\oplus}\right)^{1/2}\left(\frac{D}{\text{AU}}\right)^{1/2}\left(\frac{R}{R_\oplus}\right)^{-1}\ll 1,
	\label{graestimate}
\end{equation}
which indicates that this root lies well outside the integration domain. The second condition is that Equation (\ref{sommercon}) must be satisfied. For the functions $f$ and $g$ defined above, this equation can be recast into an equivalent form $\tilde{a}\left|J_1(\tilde{a}\tilde{r})\right|\ll\tilde{r}\left|J_0(\tilde{a}\tilde{r})\right|$. A sufficient condition for this inequality to hold is $\tilde{a}\ll\tilde{R}$ (i.e., $a\ll R$). Applying the Sommerfeld approximation (\ref{somcon}), we obtain
\begin{equation}
	\frac{\psi}{\psi_0}\approx -J_0\left(\tilde{a}\tilde{r}\right)\left(1-\frac{\tilde{R}_E^2}{\tilde{r}^2}\right)^{-1}\bigg|_{\tilde{R}}^\infty
	\approx J_0\left(\tilde{a}\tilde{R}\right),
	\label{appf}
\end{equation}
where we have omitted the preceding complex exponential factor, whose modulus is unity, for convenience.

The magnification can be approximated as
\begin{equation}
	F\approx J_0\left(\tilde{a}\tilde{R}\right)^2\approx\frac{1}{\pi\tilde{a}\tilde{R}}\left[1+\sin{\left(2\tilde{a}\tilde{R}\right)}\right],
	\label{intenapprox}
\end{equation}
where in the second equality, we have used the asymptotic form of the Bessel function:
\begin{equation}
	J_0(\alpha)\approx\sqrt{\frac{2}{\pi\alpha}}\cos{\left(\alpha-\frac{\pi}{4}\right)},\quad\text{when}\ \ \alpha\gtrsim1.
	\label{besselexpand}
\end{equation}
Equation (\ref{intenapprox}) tells us two useful relations:
\begin{equation}
	\Delta\nu=\frac{cD}{2aR},\quad \left<F\right>_\nu=\frac{1}{\pi^2}\frac{\Delta\nu}{\nu}, \quad\text{when}\ \  \frac{r_F^2}{R}\lesssim a\ll R.
	\label{twouf}
\end{equation}
The first relation shows that the fringe spacing is jointly determined by $a$, $R$, and $D$. Although the fringe spacing is derived under the approximation $a\ll R$, our numerical evaluation of the diffraction integral in the next section shows that this relation remains valid as long as $a<R$. The second relation indicates that the frequency-averaged magnification decreases as the fringes become more closely spaced.

\subsubsection{The case of $a\gg R$}

When $\tilde{a}\gg\tilde{R}$ (i.e., $a\gg R$), the above derivation breaks down because the Bessel function term $\tilde{r}J_0(\tilde{a}\tilde{r})$ oscillates more rapidly than the exponential factor $\exp{\left[ig(\tilde{r})\right]}$, and Equation (\ref{sommercon}) may no longer be satisfied. We therefore adopt an alternative approach to evaluate the integral. In the regime $\tilde{a}\gg\tilde{R}$, we have $\tilde{a}\tilde{r}>\tilde{a}\tilde{R}\gg\tilde{R}^2>1$, where the normalized planetary radius is given by $\tilde{R}\approx75(R/R_\oplus)(\nu/\text{GHz})^{1/2}(D/\text{AU})^{-1/2}$. We can therefore first use Equation (\ref{besselexpand}) to approximate the Bessel function $J_0(\tilde{a}\tilde{r})$ as a sum of two exponential terms:
\begin{equation}
	J_0\left(\tilde{a}\tilde{r}\right)\approx\frac{1}{\sqrt{2\pi\tilde{a}\tilde{r}}}\left\{\exp{\left[i\left(\tilde{a}\tilde{r}-\frac{\pi}{4}\right)\right]}+\exp{\left[-i\left(\tilde{a}\tilde{r}-\frac{\pi}{4}\right)\right]}\right\}.
	\label{bessel}
\end{equation}
Substituting this approximation into the diffraction integral (\ref{diffgravles}), we obtain
\begin{equation}
	\begin{aligned}
		&\frac{\psi}{\psi_0}\approx\frac{\psi_1}{\psi_0}+\frac{\psi_2}{\psi_0},\\
		&\frac{\psi_1}{\psi_0}=\frac{1}{\sqrt{2\pi\tilde{a}}}\int_{\tilde{R}}^\infty \sqrt{\tilde{r}}\exp{\left[i\Phi_1(\tilde{r})\right]}d\tilde{r},\\
		&\frac{\psi_2}{\psi_0}=\frac{1}{\sqrt{2\pi\tilde{a}}}\int_{\tilde{R}}^\infty \sqrt{\tilde{r}}\exp{\left[i\Phi_2(\tilde{r})\right]}d\tilde{r},\\
		&\Phi_1(\tilde{r})=\frac{1}{2}\tilde{r}^2-\tilde{R}_E^2\ln{\tilde{r}}+\tilde{a}\tilde{r}-\frac{\pi}{4},\\
		&\Phi_2(\tilde{r})=\frac{1}{2}\tilde{r}^2-\tilde{R}_E^2\ln{\tilde{r}}-\tilde{a}\tilde{r}+\frac{\pi}{4}.
		\label{splittwo}
	\end{aligned}
\end{equation}
The integral is thus decomposed into two parts: $\psi_1/\psi_0$ and $\psi_2/\psi_0$.

For the first part, $\psi_1/\psi_0$, the stationary point satisfying $\Phi_1^\prime(\tilde{r})=0$ is located at $\tilde{r}=(\sqrt{\tilde{a}^2+4\tilde{R}_E^2}-\tilde{a})/2\approx\tilde{R}_E^2/\tilde{a}\ll\tilde{R}$. We can further verify that the required condition (\ref{sommercon}) for the Sommerfeld approximation is still satisfied. Therefore, this integral can be directly evaluated using the Sommerfeld approximation (\ref{somcon}). For the second part, $\psi_2/\psi_0$, the stationary point satisfying $\Phi_2^\prime(\tilde{r})=0$ is located at $\tilde{r}=(\sqrt{\tilde{a}^2+4\tilde{R}_E^2}+\tilde{a})/2\approx\tilde{a}+\tilde{R}_E^2/\tilde{a}\gg\tilde{R}$, and thus the Sommerfeld approximation is no longer applicable. Instead, we evaluate this integral using the stationary phase approximation (\ref{spa}). The corresponding validity condition in Equation (\ref{staphacon}) can also be verified. Combining the two parts, we obtain the following expression for the magnification:
\begin{equation}
	\begin{aligned}
		&F\approx F_1+F_2+2\sqrt{F_1 F_2}\cos{\left[\frac{1}{2}\left(\tilde{a}+\tilde{R}\right)^2+\tilde{R}_E^2\ln{\left(\frac{\tilde{a}}{\tilde{R}}\right)}-\frac{\pi}{4}\right]},\\
		&F_1=\frac{\tilde{R}}{2\pi\tilde{a}(\tilde{a}+\tilde{R})^2},\quad F_2=1.
		\label{abovee}
	\end{aligned}
\end{equation}
This expression has a clear physical interpretation: it describes the interference between two coherent components. The first component, characterized by $F_1$, corresponds to the diffracted wave, whereas the second, characterized by $F_2$, represents the directly propagating wave without diffraction.

From Equation (\ref{abovee}), we can derive the frequency interval between adjacent fringes and the frequency-averaged magnification:
\begin{equation}
	\begin{aligned}
		&\Delta\nu=\frac{2cD}{\left(a+R\right)^2}\left[1+\frac{2\tilde{R}_E^2}{\tilde{R}^2}\frac{\ln{(\tilde{a}/\tilde{R})}}{(1+\tilde{a}/\tilde{R})^2}\right]^{-1}\approx\frac{2cD}{(a+R)^2},\\
		&\left<F\right>_\nu=1+\frac{1/\tilde{R}^2}{2\pi(\tilde{a}/\tilde{R})(1+\tilde{a}/\tilde{R})^2}\approx1,\quad\text{when}\ \ a\gg R.
		\label{fit}
	\end{aligned}
\end{equation}
Here, the small quantities have been neglected: $\tilde{R}_E^2/\tilde{R}^2\ll1$, $\ln(\tilde{a}/\tilde{R})/(1+\tilde{a}/\tilde{R})^2<0.08$, and $1/\left[2\pi(\tilde{a}/\tilde{R})(1+\tilde{a}/\tilde{R})^{2}\right]<0.04$. Similarly, we will show in the following subsection that the expression for the fringe spacing remains valid as long as $a>R$.

\subsubsection{The case of $a\approx R$}

The third important regime occurs when $\tilde{a}\approx\tilde{R}$ (i.e., $a\approx R$). In this case, we can still use the decomposition given in Equation (\ref{splittwo}), but the evaluation of the second component, $\psi_2/\psi_0$, needs special treatment. In particular, the stationary point determined by $\Phi_2^\prime(\tilde{r})=0$ is located at $\tilde{r}\approx\tilde{a}\approx\tilde{R}$, i.e., close to the lower endpoint. Consequently, the standard stationary phase approximation (\ref{spa}) is no longer accurate to describe this integral. If $|\tilde{a}-\tilde{R}|\lesssim1$, we can apply the approximation given by Equation (\ref{endpoint}), which yields
\begin{equation}
	\frac{\psi_2}{\psi_0}\approx\frac{1}{\sqrt{2}}\exp{\left[i\Phi_2(\tilde{a})\right]}\left[\frac{1}{\sqrt{2}}\exp{\left(i\frac{\pi}{4}\right)}+\text{Fresnel}\left(\frac{\tilde{a}-\tilde{R}}{\sqrt{\pi}}\right)\right].
	\label{fresnelapp}
\end{equation}

The expression for the magnification is rather lengthy, and we therefore do not present its general form here. However, a particularly simple result can be obtained in the special case $\tilde{a}=\tilde{R}$, for which the magnification reduces to
\begin{equation}
	\begin{aligned}
		&F\approx F_1+F_2+2\sqrt{F_1 F_2}\cos{\left(2\tilde{R}^2-\frac{\pi}{4}\right)},\\
		&F_1=\frac{1}{8\pi\tilde{R}^2},\quad F_2=\frac{1}{4}.
		\label{aequalr}
	\end{aligned}
\end{equation}
From this expression, we obtain the corresponding frequency spacing between adjacent fringes and the frequency-averaged magnification:
\begin{equation}
	\Delta\nu=\frac{cD}{2R^2},\quad \left<F\right>_\nu=\frac{1}{4}+\frac{1}{8\pi\tilde{R}^2}\approx\frac{1}{4},\quad\text{when}\ \ a=R.
	\label{aequrdnu}
\end{equation}
Interestingly, the fringe spacing is identical to that obtained in Equations (\ref{twouf}) and (\ref{fit}) for $a=R$.

\subsubsection{Discussion}

In the above approximations, the contribution of the gravitational term to the magnification can be treated as a small correction and thus neglected. The reason is that the gravitational term in Equation (\ref{diffgravles}) varies slowly for $\tilde{r}>\tilde{R}$. Its contribution to the integral is therefore negligible. In contrast, a compact object is much more massive and has a much smaller radius. Consequently, the gravitational contribution to the integral may become significant, and gravity can play an important role in determining the observed intensity. We briefly discuss the case of a compact object companion in Appendix \ref{comob}.

In realistic observations, the fringe spacing $\Delta\nu$ cannot be arbitrarily small or large. The intrinsic temporal coherence of the FRB emission may impose a physical constraint on the minimum fringe spacing, characterized by the inverse coherence time $\sim1/\tau_c$. The telescope frequency resolution $\delta\nu$ also sets an observational limit on the smallest resolvable fringe spacing. For typical observations at $1\text{ GHz}$, a frequency resolution of $\delta\nu\sim100\text{ kHz}$ can be achieved. Since the intrinsic coherence time of FRB emission remains poorly constrained, we simply adopt $\Delta\nu/\nu\sim10^{-4}$ as the minimum observable fractional fringe spacing. On the other hand, FRBs often exhibit relatively narrow spectral bandwidths \citep{Kumar2023,Zhang2023a,Brown2024,Zhou2025}. To ensure that the oscillatory spectral features can be resolved within the FRB bandwidth, we adopt $\Delta\nu/\nu\sim 0.1$ as an empirical criterion for the upper limit. For an order-of-magnitude estimate, we take $\tilde{a}\sim\tilde{R}$. The above constraints then lead to
\begin{equation}
	0.074R_\oplus \lesssim R \left(\frac{\nu}{\text{GHz}}\right)^{1/2}\left(\frac{D}{\text{AU}}\right)^{-1/2}\lesssim 2.4 R_\oplus.
	\label{conplanetradius}
\end{equation}
This radius range is one to two orders of magnitude larger than the Fresnel scale defined in Equation (\ref{fresnelscale}), and falls squarely within the typical sizes of some planets.

\subsection{Numerical Results}

In this subsection, we numerically evaluate the diffraction integral in Equation (\ref{geneint}). To facilitate the numerical calculations and comparisons across different observing frequencies, we first introduce a benchmark frequency $\nu_0$ (or equivalently, a benchmark wavelength $\lambda_0$). Since the Fresnel scale depends on frequency as $r_F\propto\nu^{-1/2}$, any dimensionless quantity defined in terms of the Fresnel scale, such as $\tilde{R}$, can be expressed as a frequency-dependent quantity,
\begin{equation}
	\tilde{R}=\tilde{R}_0\left(\frac{\nu}{\nu_0}\right)^{1/2},\quad \tilde{R}_0\equiv\frac{R}{r_{F,0}},\quad r_{F,0}\equiv\sqrt{\frac{\lambda_0 D}{2\pi}}.
\end{equation}
Here, $\tilde{R}_0$ is the dimensionless radius evaluated at the benchmark frequency $\nu_0$. Following the same convention, we define $\tilde{a}_0$ as the dimensionless benchmark parameter for the other characteristic length scale $a$.

\begin{figure*}
	\centering
	\includegraphics[width=1\textwidth]{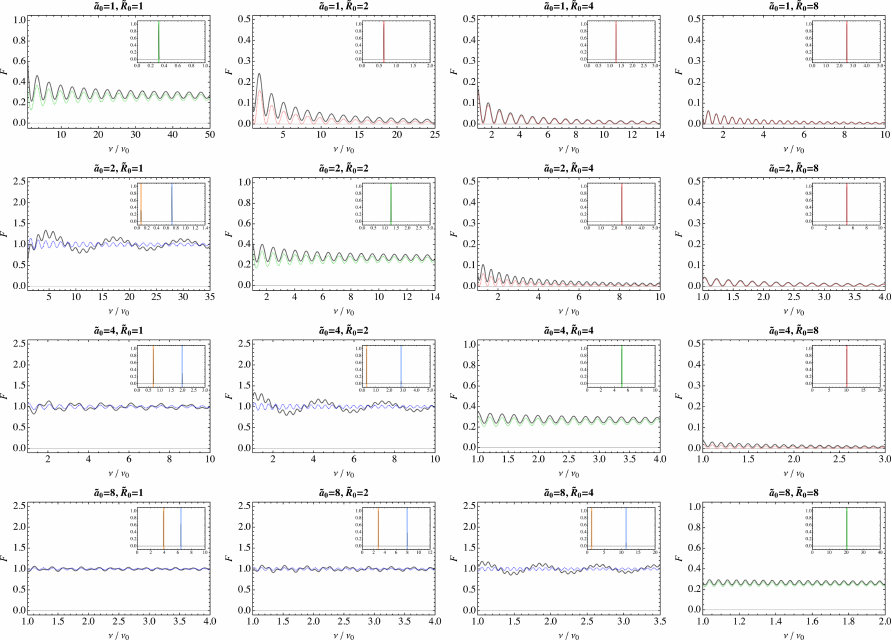}
	\caption{The magnification $F$ as a function of frequency for different combinations of the dimensionless parameters $\tilde{a}_0$ and $\tilde{R}_0$. Both parameters take values of 1, 2, 4, and 8, resulting in 16 combinations. The black solid curves show the numerical results obtained from the diffraction integral (\ref{geneint}), while the red, blue, and green dotted curves represent the semi-analytic results given by Equations (\ref{intenapprox}), (\ref{abovee}), and (\ref{aequalr}), respectively. The insets show the corresponding normalized Fourier power spectra of the numerical magnification curves, plotted against the inverse dimensionless frequency, $(\nu/\nu_0)^{-1}$. The red, blue, green, and orange vertical lines in the Fourier spectra indicate the fringe spacings given by Equations (\ref{equ1}), (\ref{equ2}), (\ref{equ3}), and (\ref{fre3}), respectively.}
	\label{fnu}
\end{figure*}

We then explore the frequency-dependent magnification $F$ for different combinations of $\tilde{a}_0$ and $\tilde{R}_0$. Specifically, we consider four representative values for each parameter, $\tilde{a}_0,\tilde{R}_0\in\{1,2,4,8\}$, which yields 16 pairwise combinations in total. The resulting frequency-dependent magnification curves are presented in Figure \ref{fnu}. As can be seen, the magnification exhibits distinct oscillatory behaviors as a function of frequency for different parameter combinations. This behavior reflects the dependence of diffraction on the characteristic geometric scales. For comparison, we also show the corresponding semi-analytic results. This comparison allows us to assess the accuracy and applicability of the semi-analytic approximations over the parameter space explored.

The oscillatory behavior of the magnification depends on the relative values of $\tilde{a}_0$ and $\tilde{R}_0$. When $\tilde{a}_0<\tilde{R}_0$, the magnification exhibits nearly monochromatic oscillations with a gradually decreasing amplitude. We find that the fringe spacing agrees precisely with the prediction of Equation (\ref{twouf}):
\begin{equation}
	\frac{\Delta\nu}{\nu_0}=\frac{\pi}{\tilde{a}_0\tilde{R}_0},\quad\text{when}\ \ \frac{1}{\tilde{R}_0}\lesssim\tilde{a}_0<\tilde{R}_0.
	\label{equ1}
\end{equation}
To verify this relation, we perform Fourier spectral analysis of the numerically calculated magnification curves over the frequency range $1\leq\nu/\nu_0\leq200$. The dominant period identified in the Fourier spectra agrees with the above value, even though the semi-analytic derivation of Equation (\ref{twouf}) assumes $\tilde{a}\ll\tilde{R}$.

A similar agreement is found for the case $\tilde{a}_0>\tilde{R}_0$. In this regime, the fringe spacing is well described by the semi-analytic expression derived from Equation (\ref{fit}):
\begin{equation}
	\frac{\Delta\nu}{\nu_0}=\frac{4\pi}{(\tilde{a}_0+\tilde{R}_0)^2},\quad\text{when}\ \ \tilde{a}_0>\tilde{R}_0.
	\label{equ2}
\end{equation}
Our Fourier analysis confirms that this expression accurately predicts the dominant oscillation period whenever $\tilde{a}_0>\tilde{R}_0$. In the case of $\tilde{a}_0=\tilde{R}_0$, Equations (\ref{equ1}) and (\ref{equ2}) yield the same fringe spacing
\begin{equation}
	\frac{\Delta\nu}{\nu_0}=\frac{\pi}{\tilde{R}_0^2},\quad\text{when}\ \ \tilde{a}_0=\tilde{R}_0,
	\label{equ3}
\end{equation}
which can also be derived directly from Equation (\ref{aequrdnu}).

We also identify an additional, slower component in the Fourier spectra when $\tilde{a}_0>\tilde{R}_0$. This is also evident in the magnification curves, which exhibit two distinct oscillatory components: a relatively rapid oscillation characterized by Equation (\ref{equ2}), and a slower modulation that forms a broader envelope. The frequency spacing associated with this slower modulation is well described by
\begin{equation}
	\frac{\Delta\nu^\prime}{\nu_0}=\frac{4\pi}{(\tilde{a}_0-\tilde{R}_0)^2},\quad\text{when}\ \ \tilde{a}_0>\tilde{R}_0.
	\label{fre3}
\end{equation}
This additional component originates from the Fresnel function in Equation (\ref{fresnelapp}). In the asymptotic regime $\alpha\gg1$, the Fresnel function can be approximated using the Sommerfeld approximation (\ref{somcon}),
\begin{equation}
	\begin{aligned}
		\text{Fresnel}(\alpha)&=\text{Fresnel}(\infty)-\int_\alpha^{\infty}\exp{\left(i\frac{\pi}{2}\beta^2\right)}d\beta\\
		&\approx\frac{1}{\sqrt{2}}\exp{\left(i\frac{\pi}{4}\right)}+\frac{\exp{(i\pi\alpha^2/2)}}{i\pi\alpha}.
		\label{fresnelexpand}
	\end{aligned}
\end{equation}
When the contribution from the second component, i.e., $\psi_2/\psi_0$ in Equation (\ref{fresnelapp}), dominates the magnification (as is typically the case for $\tilde{a}\gg\tilde{R}$), substituting $\alpha=(\tilde{a}-\tilde{R})/\sqrt{\pi}$ into Equation (\ref{fresnelexpand}) reveals an oscillatory exponential term that leads to the frequency spacing given by Equation (\ref{fre3}).

\begin{figure*}
	\centering
	\includegraphics[width=0.9\textwidth]{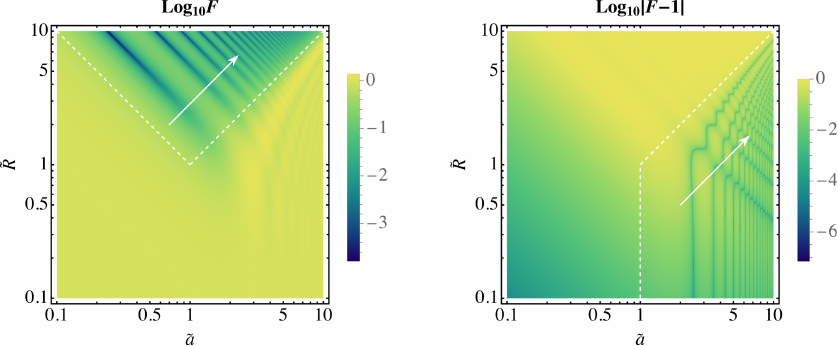}
	\caption{The magnification $F$ as a function of the dimensionless parameters $\tilde{a}$ and $\tilde{R}$. Both parameters are varied over the range $(0.1,10)$, with both axes shown on logarithmic scales. The left panel shows $\log_{10} F$, while the right panel shows $\log_{10}|F-1|$. The white dashed lines delineate the region in parameter space where significant fringes are expected. The white arrow indicates the direction of evolution in parameter space as the frequency increases.}
	\label{farplt}
\end{figure*}

We further perform a systematic parameter space scan over $\tilde{a}\in(0.1,10)$ and $\tilde{R}\in(0.1,10)$, and calculate the magnification $F$ for different combinations of these two parameters. We restrict the parameter range to these values because the fringes become increasingly difficult to resolve by eye at larger values of $\tilde{a}$ and $\tilde{R}$. The two-dimensional distributions are presented in Figure \ref{farplt}. This parameter-space exploration allows us to investigate the dependence of the magnification on the geometric scales and identify the regions where pronounced fringes emerge. When $\tilde{a}<\tilde{R}$, the magnification curves exhibit oscillations with a lower bound at $F=0$. We therefore show $\log_{10}F$ in the left panel of Figure \ref{farplt}. Pronounced fringes are found in the region $\tilde{a}<\tilde{R}$ and $1<\tilde{a}\tilde{R}$. As the observing frequency increases, the corresponding trajectory in the $(\tilde{a},\tilde{R})$ parameter space follows a direction with a $45^\circ$ inclination, as indicated by the white arrow. In contrast, when $\tilde{a}>\tilde{R}$, the magnification oscillates around $F\approx1$. In this regime, we show $\log_{10}|F-1|$ in the right panel of Figure \ref{farplt}. Pronounced fringes are found in the region $\tilde{R}<\tilde{a}$ and $1<\tilde{a}$.

We have also numerically evaluated the integral in Equation (\ref{diffgravles}) for different values of $\tilde{R}_E$ satisfying Equation (\ref{graestimate}). We find that the results obtained by including the gravitational term show no significant differences from those obtained using Equation (\ref{geneint}), and therefore do not present them here.

\section{Extended Source}\label{extendsource}

For an extended source, rather than a point source, the superposition of radiation from different locations within the emission region may wash out the diffraction fringes and reduce their visibility. One limiting case is that the radiation from the entire emission region maintains a well-defined phase relationship, such that the electric fields from different parts of the source add coherently. In the opposite limit, the emission region consists of numerous intrinsically coherent patches (but these patches are mutually incoherent), whose characteristic sizes are much smaller than the overall size of the visible portion of the emission region (hereafter referred to as the apparent emission region). In this case, the observed radiation can be described as an incoherent superposition of the contributions from individual patches. At present, it remains unclear which of these scenarios better describes FRBs. In this work, we adopt the latter scenario as a working assumption, following previous studies \citep[e.g.,][]{Beniamini2025,Huang2026}. This assumption provides a conservative estimate of the visibility of the spectral fringes.

\begin{figure}
	\centering
	\includegraphics[width=0.35\textwidth]{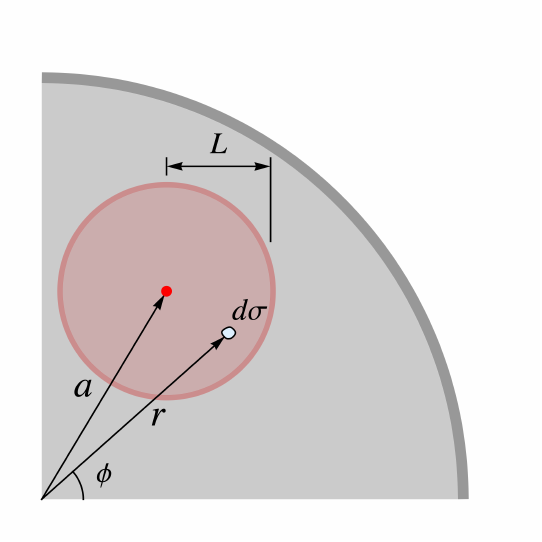}
	\caption{Schematic illustration of the occultation geometry as viewed by the observer. The gray disk represents the planetary body, of which only a quarter is shown, while the red region behind it indicates the apparent emission region, which is assumed to be an ideal circular disk for simplicity. The sizes of the planet and emission region are exaggerated for illustrative purposes.}
	\label{espic}
\end{figure}

We consider the apparent emission region consisting of $N_p$ mutually incoherent patches. Since different patches generally have different impact parameters, which we denote by $a_i$, the total observed intensity can be expressed as
\begin{equation}
	I_\text{ext}=\sum_{i=1}^{N_p} I_i\left(\tilde{a}_i,\tilde{R}\right).
\end{equation}
For simplicity, we assume a uniform surface brightness across the apparent emission region and model it as an ideal circular disk of radius $L$, as illustrated in Figure \ref{espic}. In the limit of $N_p\gg1$, the discrete sum can be approximated by a continuous integral, and the total amplification can be written as
\begin{equation}
	F_\text{ext}=\int_\Sigma F\left(\tilde{r},\tilde{R}\right)\frac{d \sigma}{\pi L^2},
\end{equation}
where $\Sigma$ denotes the apparent emission region, and $d\sigma$ is the infinitesimal area element.

To evaluate this integral, we adopt polar coordinates centered on the planet, such that $d\sigma=rdrd\phi$. Here, we use $a$ to denote the projected distance between the center of the planet and the center of the apparent emission region, while $r$ denotes the projected distance from the planetary center to the area element $d\sigma$. Depending on the relative positions of the planet and the apparent emission region, we consider two cases. When $L\leq a$, the center of the planet is not within the apparent emission region (as viewed by the observer), and the total amplification is given by
\begin{equation}
	F_\text{ext}=\frac{2}{\pi\tilde{L}^2}\int_{\tilde{a}-\tilde{L}}^{\tilde{a}+\tilde{L}}\tilde{r}F\left(\tilde{r},\tilde{R}\right)\arccos{\left(\frac{\tilde{r}^2+\tilde{a}^2-\tilde{L}^2}{2\tilde{a}\tilde{r}}\right)}d\tilde{r}.
\end{equation}
On the other hand, when $0\leq a<L$, the center of the planet lies within the apparent emission region, and we obtain
\begin{equation}
	\begin{aligned}
		F_\text{ext}&=\frac{2}{\tilde{L}^2}\int_0^{\tilde{L}-\tilde{a}}\tilde{r}F\left(\tilde{r},\tilde{R}\right)d\tilde{r}\\
		&+\frac{2}{\pi\tilde{L}^2}\int_{\tilde{L}-\tilde{a}}^{\tilde{L}+\tilde{a}}\tilde{r}F\left(\tilde{r},\tilde{R}\right)\arccos{\left(\frac{\tilde{r}^2+\tilde{a}^2-\tilde{L}^2}{2\tilde{a}\tilde{r}}\right)}d\tilde{r}.
	\end{aligned}
\end{equation}
So far, we have expressed the magnification of an extended source as $F_\text{ext}(\tilde{a},\tilde{R},\tilde{L})$. Let us fix a set of parameters $\tilde{a}_0$, $\tilde{R}_0$, and $\tilde{L}_0$, and investigate how $F_\text{ext}$ varies with frequency. For a GHz radio wave with a wavelength of $\lambda_0=30\text{ cm}$, and an Earth-like planet located approximately 1 AU from the FRB source, we have $\tilde{R}_0\approx75$. In the following, we consider two different cases, distinguished by the value of $\tilde{a}_0$, to investigate how source extension affects the visibility of spectral fringes in each case.

\begin{figure*}
	\centering
	\includegraphics[width=1\textwidth]{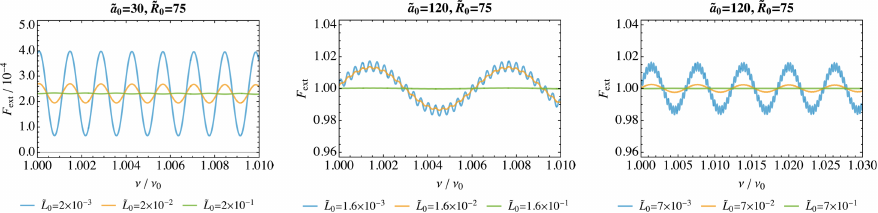}
	\caption{The amplification as a function of frequency for an extended source. The left panel shows the results for $\tilde{a}_0=30$ and $\tilde{R}_0=75$. The middle and right panels show the results for $\tilde{a}_0=120$ and $\tilde{R}_0=75$. Different curves correspond to different values of the dimensionless source size $\tilde{L}_0$. The spectral fringes become progressively less pronounced as the source size increases.}
	\label{fextvsnu}
\end{figure*}

In the case of $a<R$, to avoid significant smearing of the spectral fringes, a simple order-of-magnitude estimate based on Equation (\ref{intenapprox}) yields $2\tilde{L}\tilde{R}<\pi$, which leads to the following constraint:
\begin{equation}
	L\lesssim\frac{cD}{4 R\nu}\approx1.8\times10^5\text{ cm}\left(\frac{D}{\text{AU}}\right)\left(\frac{R}{R_\oplus}\right)^{-1}\left(\frac{\nu}{\text{GHz}}\right)^{-1}.
	\label{limiter}
\end{equation}
This constraint indicates that the apparent emission region must be compact for the spectral fringes to remain observable, potentially requiring it to be confined within the magnetosphere if the FRB source is a neutron star. We plot the amplification as a function of frequency for $\tilde{a}_0=30$ and $\tilde{R}_0=75$ in the left panel of Figure \ref{fextvsnu}. For these parameters, the critical scale given by Equation (\ref{limiter}) can be expressed as $\tilde{L}_0\lesssim 2\times10^{-2}(\nu/\nu_0)^{-1}$. We therefore consider three representative values of $\tilde{L}_0=2\times10^{-3}$, $2\times10^{-2}$, and $2\times10^{-1}$, to illustrate the progressive reduction in fringe visibility.

In the case of $a>R$, the amplification curve exhibits two distinct oscillation components. We first consider the component characterized by Equation (\ref{abovee}). Introducing a small perturbation $\tilde{L}$ to $\tilde{a}$, where $\tilde{L}\ll\tilde{a}$, we require the phase change in the cosine term to be smaller than $\pi$. This yields
\begin{equation}
	L\lesssim\frac{cD}{2\left(a+R\right)\nu} \approx1.8\times10^5\text{ cm}\left(\frac{D}{\text{AU}}\right)\left(\frac{a+R}{2R_\oplus}\right)^{-1}\left(\frac{\nu}{\text{GHz}}\right)^{-1}.
	\label{arlplus}
\end{equation}
We adopt $\tilde{a}_0=120$ and $\tilde{R}_0=75$, and plot the corresponding amplification curve as a function of frequency in the middle panel of Figure \ref{fextvsnu}. For these parameters, the constraint becomes $\tilde{L}_0\lesssim 1.6\times10^{-2}(\nu/\nu_0)^{-1}$. We therefore consider three representative values of $\tilde{L}_0=1.6\times10^{-3}$, $1.6\times10^{-2}$, and $1.6\times10^{-1}$, to illustrate how fringe visibility decreases as the source size increases.

The second oscillation component, with a different fringe spacing, is described by Equation (\ref{fre3}). Following the same approach, we obtain
\begin{equation}
	L\lesssim\frac{cD}{2\left(a-R\right)\nu}\approx3.5\times10^5\text{ cm}\left(\frac{D}{\text{AU}}\right)\left(\frac{a-R}{R_\oplus}\right)^{-1}\left(\frac{\nu}{\text{GHz}}\right)^{-1}.
	\label{arlminus}
\end{equation}
For $\tilde{a}_0=120$ and $\tilde{R}_0=75$, this constraint becomes $\tilde{L}_0\lesssim7\times10^{-2}(\nu/\nu_0)$. We again consider three representative values of $\tilde{L}_0=7\times10^{-3}$, $7\times10^{-2}$, and $7\times10^{-1}$, to illustrate the corresponding reduction in fringe visibility, as shown in the right panel of Figure \ref{fextvsnu}. Since Equation (\ref{arlplus}) gives a more stringent constraint than Equation (\ref{arlminus}), the finite-source-size effect first smears out the rapidly oscillating component and subsequently suppresses the slow component as $\tilde{L}_0$ increases.

\begin{figure}
	\centering
	\includegraphics[width=0.4\textwidth]{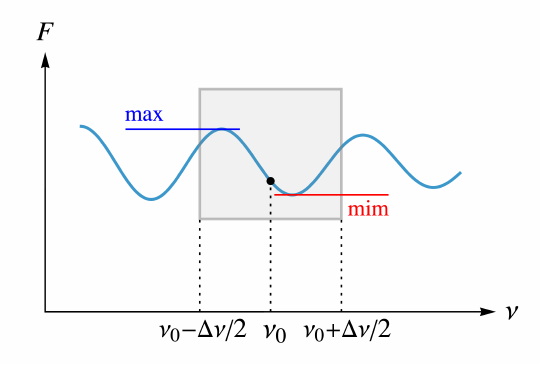}
	\caption{Schematic illustration of the definition of the fringe visibility $\eta$. The gray region denotes the frequency window used to calculate $\eta$. The window is center at $\nu=\nu_0$, and has a width equal to the fringe spacing $\Delta\nu$.}
	\label{escschematic}
\end{figure}

\begin{figure*}
	\centering
	\includegraphics[width=1\textwidth]{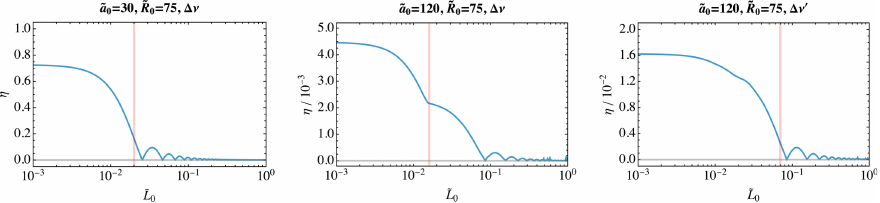}
	\caption{The visibility of the spectral fringe, defined by Equation (\ref{visibility}) as a function of the extended source size $\tilde{L}_0$. The red vertical lines indicate the order-of-magnitude estimates for the critical values of $\tilde{L}_0$, around which the visibility decreases significantly.}
	\label{etalplt}
\end{figure*}

We further quantify the spectral fringe visibility by defining
\begin{equation}
	\eta=\frac{F_\text{max}-F_\text{min}}{F_\text{max}+F_\text{min}},
	\label{visibility}
\end{equation}
where $F_\text{max}$ and $F_\text{min}$ denote the local maximum and minimum values of $F(\nu)$ near $\nu=\nu_0$, respectively. This definition is illustrated schematically in Figure \ref{escschematic}. Specifically, we identify the local maximum and minimum of $F(\nu)$ within a frequency window centered at $\nu_0$ with a width equal to the fringe spacing $\Delta\nu$. These values are then used to calculate $\eta$. Using this local definition, we evaluate the fringe visibility $\eta$ as a function of the extended source size $\tilde{L}_0$ for the three cases discussed above, as shown in Figure \ref{etalplt}. The visibility decreases as the apparent emission region size $\tilde{L}_0$ increases. The critical value of $\tilde{L}_0$ is also indicated in each subfigure. These values agree well with the corresponding values of $\tilde{L}_0$ at which the visibility decreases most rapidly.

\section{Parameter Inference from Fringes}\label{paraestimate}

In this section, we investigate the effects of the planet's orbital motion on the spectral fringes and discuss how the geometric sizes of the planet and its orbit can be inferred from the observed fringe patterns. During an occultation event, an FRB typically lasts for a few milliseconds, and the planet therefore travels a distance of approximately
\begin{equation}
	\begin{aligned}
		\Delta l&\sim\sqrt{\frac{GM}{D}}\Delta \tau\\
		&\approx3.5\times10^3 \text{ cm}\left(\frac{M}{1.4M_\odot}\right)^{1/2}\left(\frac{D}{\text{AU}}\right)^{-1/2}\left(\frac{\Delta \tau}{10^{-3}\text{ s}}\right),
		\label{smallscale}
	\end{aligned}
\end{equation}
Since this displacement is sufficiently small to be neglected in the diffraction calculation, an FRB occultation event can be treated as a quasi-static process.

If the occultation is observed only once, it is generally difficult to extract meaningful information from the spectral fringes, since the relevant geometric parameters are degenerate in the fringe spacing $\Delta\nu$. We therefore require repeating FRBs to monitor the occultation process over an extended period as the planet moves along its orbit. Another important timescale is the total duration of the occultation, which has a characteristic timescale
\begin{equation}
	\begin{aligned}
		t_\text{eclipse}&\sim\frac{2R}{\sqrt{GM/D}}\\
		&\approx 6\text{ min}\left(\frac{M}{1.4M_\odot}\right)^{-1/2} \left(\frac{D}{\text{AU}}\right)^{-1/2}\left(\frac{R}{R_\oplus}\right).
		\label{eclipsetime}
	\end{aligned}
\end{equation}
Thus, if multiple bursts are detected within the occultation timescale, we can observe the temporal evolution of the fringe spacing, as the parameter $a$ changes with time. From simple geometrical considerations, we have (assuming a circular planetary orbit)
\begin{equation}
	a^2= a_0^2+\frac{GM}{D}\left(t-t_0\right)^2,
	\label{aconnection}
\end{equation}
where $a_0$ is the minimum perpendicular distance from the center of the planet to the source-observer line, and we take $t=t_0$ when $a=a_0$.

\begin{figure*}
	\centering
	\includegraphics[width=0.9\textwidth]{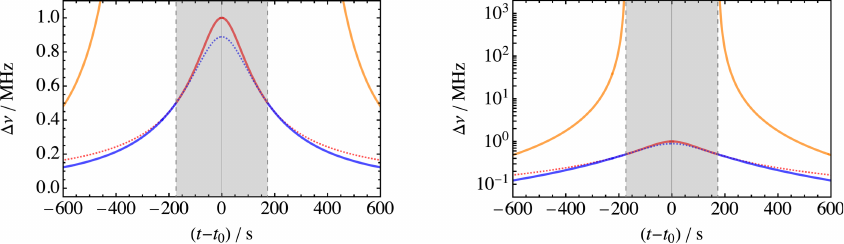}
	\caption{Fringe spacings $\Delta\nu$ and $\Delta\nu^\prime$ as functions of time $t$. We adopt the following parameter values: $\mathcal{A}=10^6\text{ s}^{-1}$, $\mathcal{B}=10^{-4}\text{ s}^{-2}$, and $\mathcal{C}=0.5$. The red, blue, and orange curves represent the fringe spacings $\Delta\nu(a\leq R)$, $\Delta\nu(a>R)$, and $\Delta\nu^\prime$, respectively. Solid curve segments indicate the observable fringe spacings. The gray shaded regions indicate the time intervals during which the planet occults the line of sight (i.e., when $a\leq R$). The right panel shows the same results on a logarithmic scale.}
	\label{piplt}
\end{figure*}

We introduce three auxiliary parameters:
\begin{equation}
	\mathcal{A}\equiv\frac{cD}{2Ra_0},\quad \mathcal{B}\equiv\frac{GM}{D a_0^2},\quad \mathcal{C}\equiv\frac{a_0}{R}.
	\label{interquantity}
\end{equation}
Substituting Equations (\ref{aconnection}) and (\ref{interquantity}) into Equations (\ref{equ1}), (\ref{equ2}), and (\ref{fre3}), we obtain
\begin{equation}
	\Delta\nu=
	\begin{cases}
		\displaystyle
		\frac{\mathcal{A}}{\sqrt{1+\mathcal{B}(t-t_0)^2}},
		& a \leq R  \\[15pt]
		\displaystyle
		\frac{4\mathcal{AC}}
		{\left(1+\mathcal{C}\sqrt{1+\mathcal{B}(t-t_0)^2}\right)^2},
		& a>R
	\end{cases}
	\label{paindeltanu}
\end{equation}
and 
\begin{equation}
	\Delta\nu^\prime=\frac{4\mathcal{AC}}{\left(1-\mathcal{C}\sqrt{1+\mathcal{B}(t-t_0)^2}\right)^2},\quad a>R.
	\label{paindeltanuprime}
\end{equation}
Figure \ref{piplt} shows the evolution of the fringe spacings $\Delta\nu$ and $\Delta\nu^\prime$ as functions of time $t$.

If we obtain a series of measurements of the fringe spacing over time $t$, we can fit the data to determine the three parameters $\mathcal{A}$, $\mathcal{B}$, and $\mathcal{C}$. These parameters can be used to infer the planetary radius and orbital radius:
\begin{equation}
	R=\left(\frac{GMc}{2}\frac{1}{\mathcal{A}\mathcal{B}\mathcal{C}^3}\right)^{1/4},\quad D=\left(\frac{2GM}{c}\frac{\mathcal{A}}{\mathcal{B}\mathcal{C}}\right)^{1/2}.
\end{equation}
To determine the planetary radius and orbital radius, however, we still need to assume a value for the mass of the FRB source. If the source is a neutron star, we can simply adopt $M=1.4M_\odot$ and obtain reasonably accurate estimates of the planetary radius and orbital radius, as both quantities depend only weakly on the assumed mass. Furthermore, using Kepler's third law, we can predict the orbital period, which corresponds to the recurrence time of the occultation event:
\begin{equation}
	T=\left(\frac{128\pi^4GM}{c^3}\right)^{1/4}\left(\frac{\mathcal{A}}{\mathcal{B}\mathcal{C}}\right)^{3/4}.
\end{equation}
If two consecutive occultation events are observed, the orbital period $T$ can be directly determined, and the parameter degeneracy can be broken. In this case, the planetary radius, orbital radius, and source mass can be independently inferred as
\begin{equation}
	R=\frac{cT}{4\pi}\left(\frac{\mathcal{B}}{\mathcal{A}^2}\right)^{1/2},\ \ D=\frac{cT^2}{8\pi^2}\left(\frac{\mathcal{B}\mathcal{C}}{\mathcal{A}}\right),\ \ M=\frac{c^3 T^4}{128\pi^4 G}\left(\frac{\mathcal{B}\mathcal{C}}{\mathcal{A}}\right)^3.
	\label{impoequa}
\end{equation}
This may therefore provide a method to determine whether FRBs originate from neutron stars and to measure their masses.

So far, we have assumed that the planet follows a circular orbit. We now consider the more general case of an elliptical orbit with eccentricity $e$, and suppose that the occultation occurs at a true anomaly $\beta$. The parameter $\mathcal{B}$ is then modified to
\begin{equation}
	\mathcal{B}=\frac{GM^\prime}{Da_0^2},\quad M^\prime=M\left(1+e\cos{\beta}\right).
\end{equation}
which is equivalent to replacing the host mass $M$ with an effective mass $M^\prime$. The Kepler's third law should also be modified:
\begin{equation}
	\frac{GM}{4\pi^2}=\frac{D^3}{T^2}\left(\frac{1+e\cos{\beta}}{1-e^2}\right)^3.
\end{equation}
Consequently, Equation (\ref{impoequa}) becomes
\begin{equation}
	\begin{aligned}
		&R=\frac{cT}{4\pi}\left(\frac{\mathcal{B}}{\mathcal{A}^2}\right)^{1/2}\frac{(1-e^2)^{3/2}}{\left(1+e\cos{\beta}\right)^2},\\
		&D=\frac{cT^2}{8\pi^2}\left(\frac{\mathcal{B}\mathcal{C}}{\mathcal{A}}\right)\frac{(1-e^2)^3}{\left(1+e\cos{\beta}\right)^4},\\
		&M=\frac{c^3 T^4}{128\pi^4 G}\left(\frac{\mathcal{B}\mathcal{C}}{\mathcal{A}}\right)^3\frac{(1-e^2)^6}{\left(1+e\cos{\beta}\right)^9}.
	\end{aligned}
\end{equation}
Overall, applying this method requires a sufficiently high burst repetition rate (several tens of bursts per hour) to monitor the temporal evolution of the spectral fringe spacings throughout the occultation event.

\section{Simulated FRB Signals}\label{simulated}

To illustrate the potential observational signatures of
planetary diffraction in FRB pulses, we inject the exact
Fresnel magnification pattern into simulated FRB signals. We adopt a dynamic spectrum covering 1.0--1.5 GHz, with 4096 frequency channels, a time resolution of 0.05 ms, and a burst duration of 0.5 ms. To account for intrinsic spectral variations, we introduce spectral modulation with a characteristic frequency correlation scale of $5\text{ MHz}$ and a fractional amplitude of $0.1$. We still consider an Earth-sized planet at a distance of 1 AU, with $\tilde{R}_0=75$, and investigate two configurations: $\tilde{a}_0=30$, in which the planet blocks the source-observer line, and $\tilde{a}_0=120$, in which it does not.

For the $\tilde{a}_0=30$ configuration, the predicted
spectral fringe spacing is $\Delta\nu\approx1.396
\text{ MHz}$, while the frequency-averaged magnification
is $\langle F\rangle_\nu\sim10^{-4}$. In contrast, the $\tilde{a}_0=120$ configuration produces two distinct spectral fringe components, with spacings of $\Delta\nu\approx0.330 \text{ MHz}$ and $\Delta\nu^\prime\approx6.206 \text{ MHz}$. The frequency-averaged magnification in this case is approximately unity, while the corresponding maximum fringe visibilities are $\eta\sim10^{-3}$ and $\eta^\prime\sim10^{-2}$, respectively. These results suggest that detecting planetary diffraction signatures may be challenging, owing to the severe signal attenuation and the low fringe visibility. We therefore require a low radiometric noise level and adopt a fractional radiometric noise amplitude of $3\times10^{-5}$ in our simulations, such that the time-integrated burst in the $\tilde{a}_0=30$ case achieves a characteristic $\text{S/N}\sim10$ in the spectrum. The burst in the $\tilde{a}_0=120$ configuration has a much higher overall S/N, making its low-visibility spectral fringes easier to detect.

\begin{figure*}
	\centering
	\includegraphics[width=1\textwidth]{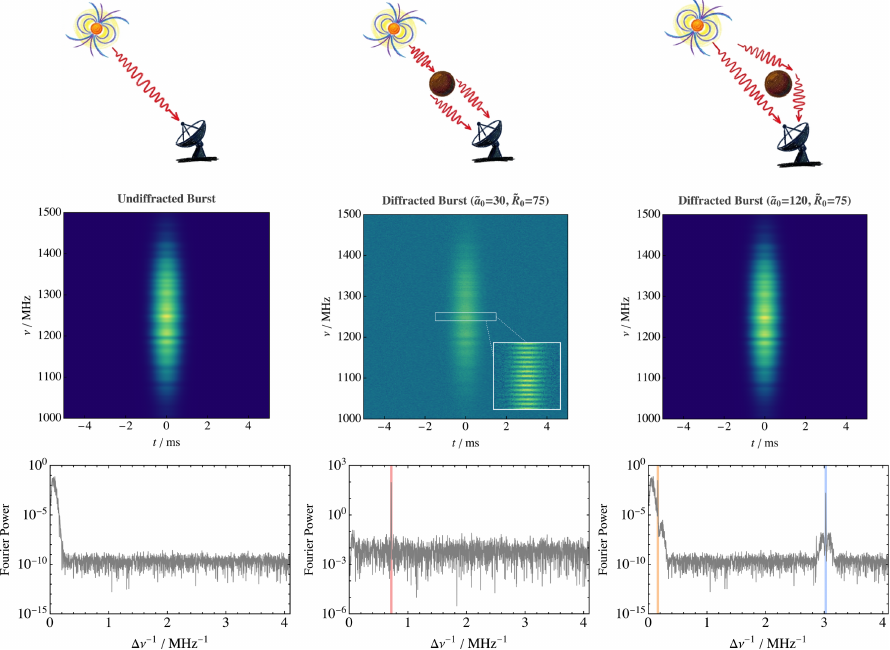}
	\caption{Planetary diffraction signatures in simulated bursts. The figure presents different diffraction configurations, their corresponding dynamic spectra, and the associated spectral periodograms. From left to right, the panels show the undiffracted burst and the diffracted bursts of two different diffraction configurations. The inset in the middle panel shows a zoomed-in view of the dynamic spectrum over the 1240--1260 MHz sub-band, revealing the fine spectral fringe structure. The red, blue, and orange vertical lines indicate the theoretically predicted spectral fringe spacings, which closely coincide with the peaks in the corresponding periodograms.}
	\label{simulsignal}
\end{figure*}

Figure \ref{simulsignal} presents the simulated signals, including the dedispersed dynamic spectra for both diffraction configurations and the undiffracted burst for comparison. The spectral periodograms of the diffracted signals exhibit prominent peaks at the inverse fringe spacings. For the $\tilde{a}_0=30$ configuration, the recovered fringe spacing is $\Delta\nu\approx1.398\text{ MHz}$, in excellent agreement with the theoretical prediction. For the $\tilde{a}_0=120$ configuration, we recover two fringe spacings of $\Delta\nu\approx0.331\text{ MHz}$ and $\Delta\nu^\prime\approx6.176\text{ MHz}$, respectively, again closely matching the theoretical values. By contrast, the periodogram of the undiffracted burst exhibits no prominent periodic features.

\section{Discussion}\label{discussion}

\subsection{The Non-unique Origins of Periodic Spectral Modulation}

Periodic or quasi-periodic spectral modulation is not unique to planetary diffraction. Previous theoretical studies have predicted similar features in FRBs in the context of  gravitational lensing \citep[e.g.,][also see Appendix \ref{comob}]{Jow2020}, plasma lensing \citep[e.g.,][]{Beniamini2026}, and even intrinsic emission processes \citep{Yang2023,Wang2024,Zhong2025}. Observationally, approximately equally spaced spectral peaks have been reported in FRB 121102 \citep{Levkov2022}, while periodic scintillation fringes have also been observed in pulsar dynamic spectra \citep[e.g.,][]{Rickett1997}. Nevertheless, a closer examination reveals that these phenomena differ from the diffraction-induced spectral fringes predicted in this work. As shown in Equation (\ref{eclipsetime}), a typical diffraction occultation event lasts for several minutes, generally shorter than the characteristic timescales associated with lensing by objects in the more distant interstellar medium. Moreover, the specific functional form governing the temporal evolution of the spectral fringe spacings, as given by Equations (\ref{paindeltanu}) and (\ref{paindeltanuprime}), provides a distinctive signature for distinguishing planetary diffraction from spectral fringes produced by these alternative mechanisms.

Recently, the zebra-like spectral fringes observed in the Crab pulsar were interpreted as diffraction patterns produced by an emitter located behind the pulsar's magnetosphere, which acts as a diffraction screen \citep{Medvedev2024,Medvedev2026}. \cite{Olibrice2026} proposed that the echo nanolensing effect in FRBs can be used to detect extragalactic planets. However, since the lensed images are expected to overlap in time and interfere coherently, the orbital modulation of their relative time delay may also manifest as a time-dependent modulation of the spectral interference fringes. These observational signatures are fundamentally distinct from those of the planetary diffraction events considered in this work.

\subsection{Possibility}

\begin{figure}
	\centering
	\includegraphics[width=0.4\textwidth]{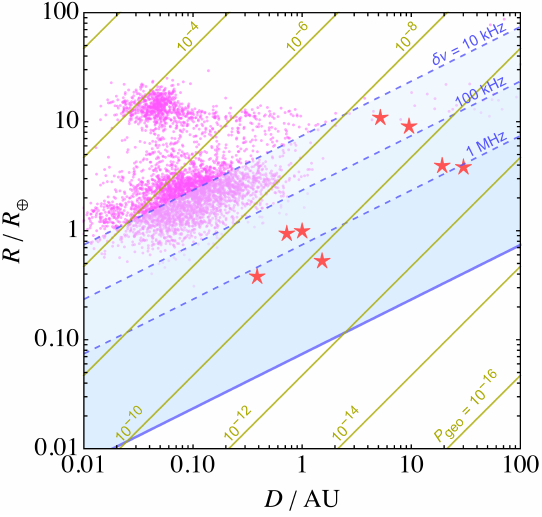}
	\caption{The parameter space of planetary radius and orbital distance over which the diffraction effect is detectable at a frequency of $1\text{ GHz}$. The blue shaded region indicates the parameter space accessible to diffraction-based detection. The blue solid line represents the minimum detectable planetary radius, limited by the narrow spectral features of FRBs, while the blue dashed lines indicate the maximum detectable planetary radius, constrained by the telescope's frequency resolution $\delta\nu$, as given by Equation (\ref{conplanetradius}). The yellow lines represent contours of the geometric probability $P_{\text{geo}}$, as given by Equation (\ref{geopossibility}). The magenta dots represent exoplanets, with their radii and orbital semi-major axes taken from the NASA Exoplanet Archive. The red stars represent the eight planets in the Solar System.}
	\label{possiplt}
\end{figure}

The probability of a planetary occultation event in an FRB is expected to be low. The occultation cross section can be approximated as $\sim \pi R^2$. A simple order-of-magnitude estimate of the geometric probability gives
\begin{equation}
	P_\text{geo}\sim\frac{\pi R^2}{4\pi D^2}\approx4.5\times10^{-10}\left(\frac{R}{R_\oplus}\right)^2 \left(\frac{D}{\text{AU}}\right)^{-2}.
	\label{geopossibility}
\end{equation}
Note that this estimate accounts only for a planet occulting the line of sight, assuming that a planet is already present at the given orbital distance. The geometric probability is sensitive to both the planetary radius and its orbital distance from the FRB source. Furthermore, the allowed planetary radius and orbital distance are constrained by Equation (\ref{conplanetradius}). Higher frequency resolution and greater flux sensitivity can expand the parameter space over which planetary occultation signatures are detectable. In Figure \ref{possiplt}, we show the parameter space over which diffraction signatures are detectable at a frequency of $1\text{ GHz}$ and compare it with the observed population of exoplanets.\footnote{The exoplanet radii and orbital semi-major axes are taken from the NASA Exoplanet Archive \citep{Christiansen2025,NEA2026}.} For this comparison, we use the orbital semi-major axes as proxies for the distances $D$. For most of the plotted exoplanets, the corresponding geometric probabilities are in the range of $10^{-8}$--$10^{-4}$. This comparison should be regarded only as a reference, since it remains unknown whether planets exist around FRB sources and, if so, what their properties and distributions are.

\section{Conclusion}\label{conclusion}

We have investigated the prospect of detecting extragalactic planets near FRB sources through diffraction. Adopting the opaque circular disk diffraction model, we calculated the amplification factor using both semi-analytic and numerical approaches. The wave-optics effect is chromatic, making it possible to detect planetary diffraction through periodic fringes in the spectra of FRBs. The spectrum of an FRB undergoing diffraction exhibits three distinct oscillatory components, whose frequency spacings are summarized in Equations (\ref{paindeltanu}) and (\ref{paindeltanuprime}). Monitoring the temporal evolution of these spectral spacings could enable us to infer both the planetary radius and its orbital distance. In practice, however,  FRBs are expected to originate from finite emission regions. An extended source can smear out the diffraction fringes when its apparent size is sufficiently large. This effect could therefore potentially be used to constrain the apparent size of the FRB emission region.

We also performed numerical experiments by injecting diffraction-induced modulation into simulated FRB signals, and demonstrated the recoverability of periodic features through spectral analysis. We also discussed other mechanisms that can produce quasi-periodic or periodic spectral fringes and highlighted planetary diffraction as a distinct mechanism owing to its characteristic timescale and specific temporal evolution. The geometric probability of a planetary occultation event is generally low, while the actual detection rate further depends on the occurrence rate of planets around FRB sources, which remains unclear. Despite these challenges, sufficiently high frequency resolution and flux sensitivity could make FRBs a promising probe of extragalactic planetary systems. The same method could also, in principle, be tested by planets around pulsars.

\section{Acknowledgments}

This work was supported by the National Natural Science Foundation of China (grant No. 12393812) and the Strategic Priority Research Program of the Chinese Academy of Sciences (grant No. XDB0550300). This research has made use of the NASA Exoplanet Archive, which is operated by the California Institute of Technology, under contract with the National Aeronautics and Space Administration under the Exoplanet Exploration Program. We acknowledge ChatGPT for its assistance in polishing parts of the manuscript, and Gemini for generating the physics schematics presented in Figures \ref{physpicture} and \ref{simulsignal}.

\appendix

\section{Two Useful Integral Approximations}\label{intapp}

In this paper, our primary goal is to evaluate the integral in Equation (\ref{diffgravles}). Such an integral form is commonly encountered in wave optics. We follow the approximations discussed by \cite{Sicardy2026} and provide a more detailed treatment of their derivations under different conditions. The following derivations are heuristic in nature and are not intended to be mathematically rigorous.

\subsection{The Sommerfeld Approximation}

If $g'(\zeta)\neq 0$ throughout the integration interval and both $f(\zeta)$ and $g'(\zeta)$ vary slowly, we may approximate
\begin{equation}
	\int_{\zeta_1}^{\zeta_2} f(\zeta)\exp{\left[ig(\zeta)\right]}d\zeta\approx f(\zeta)\frac{\exp\left[ig(\zeta)\right]}{ig'(\zeta)}\bigg|_{\zeta_1}^{\zeta_2}.
	\label{somcon}
\end{equation}
This approximation follows from integration by parts. The left-hand side can be written exactly as
\begin{equation}
	\int_{\zeta_1}^{\zeta_2} f(\zeta)\exp{\left[ig(\zeta)\right]}d\zeta
	=f(\zeta)\frac{\exp{\left[ig(\zeta)\right]}}{ig^\prime(\zeta)}\bigg|_{\zeta_1}^{\zeta_2}-\frac{1}{i}\int_{\zeta_1}^{\zeta_2}\exp{\left[ig(\zeta)\right]}\frac{d}{d\zeta}\left[\frac{f(\zeta)}{g^\prime(\zeta)}\right]d\zeta.
\end{equation}
The approximation (\ref{somcon}) is justified when the second term on the right-hand side is sufficiently small. A useful local criterion for this is
\begin{equation}
	\frac{d}{d\zeta}\left|\frac{f(\zeta)}{g^\prime(\zeta)}\right|=\left|\frac{f^\prime(\zeta)}{g^\prime(\zeta)}-\frac{f(\zeta)g^{\prime\prime}(\zeta)}{g^\prime(\zeta)^2}\right|\ll \left|f(\zeta)\right|.
	\label{sommercon}
\end{equation}
This condition equivalently clarifies the requirement that $f(\zeta)$ and $g'(\zeta)$ vary slowly. Specifically, their relative variations should be sufficiently small over a range in which the phase $g(\zeta)$ changes by an amount of order unity: $\left|f^\prime(\zeta)\Delta\zeta/f(\zeta)\right|\ll1$ and $\left|g^{\prime\prime}(\zeta)\Delta\zeta/g^\prime(\zeta)\right|\ll1$, where $\Delta\zeta\sim1/g^\prime(\zeta)$.

\subsection{The Stationary Phase Approximation}

Suppose that $g'(\zeta)=0$ has a unique root $\zeta=\zeta_s$ within the integration interval $(\zeta_1,\zeta_2)$, with $g^{\prime\prime}(\zeta_s)\neq 0$, and that $f(\zeta)$ varies slowly near $\zeta_s$. Under these conditions, the integral can be approximated by
\begin{equation}
	\int_{\zeta_1}^{\zeta_2}f(\zeta)\exp{\left[ig(\zeta)\right]}d\zeta
	\approx f(\zeta_s)\exp{\left[ig(\zeta_s)\right]}\sqrt{\frac{2\pi}{\left|g^{\prime\prime}(\zeta_s)\right|}}\exp{\left(i\frac{\pi}{4}\varepsilon\right)}.
	\label{spa}
\end{equation}
Here, $\varepsilon=\text{sgn}\left[g^{\prime\prime}(\zeta_s)\right]=\pm1$. To demonstrate this, we first expand function $g(\zeta)$ around $\zeta=\zeta_s$ to second order:
\begin{equation}
	g(\zeta)\approx g(\zeta_s)+\frac{1}{2}g^{\prime\prime}(\zeta_s)\left(\zeta-\zeta_s\right)^2.
\end{equation}
The characteristic width of the region around $\zeta_s$ that contributes significantly to the oscillatory integral is
\begin{equation}
	\Delta\zeta\sim
	\frac{1}{\sqrt{\left|g^{\prime\prime}(\zeta_s)\right|}},
\end{equation}
over which the quadratic contribution to the phase changes by an amount of order unity. If the relative variation of $f(\zeta)$ across this region is sufficiently small, namely,
\begin{equation}
	\left|\frac{f^\prime(\zeta_s)\Delta\zeta}{f(\zeta_s)}\right|\ll 1,
	\label{staphacon}
\end{equation}
then $f(\zeta)$ can be approximated by the constant $f(\zeta_s)$ in the dominant contributing region. Retaining the quadratic term in the phase, we obtain
\begin{equation}
	\int_{\zeta_1}^{\zeta_2}f(\zeta)\exp{\left[ig(\zeta)\right]}d\zeta
	\approx f(\zeta_s)\exp{\left[ig(\zeta_s)\right]}\int_{\zeta_1}^{\zeta_2}\exp{\left[i\frac{1}{2}g^{\prime\prime}(\zeta_s)\left(\zeta-\zeta_s\right)^2\right]}d\zeta.
	\label{staphaappro}
\end{equation}

We can express the integral on the right-hand side as an integral over the entire real line minus the contributions from the two exterior intervals, $(-\infty,\zeta_1)$ and $(\zeta_2,\infty)$. The integral over the entire real line can be evaluated analytically:
\begin{equation}
	\int_{-\infty}^{\infty}\exp{\left[i\frac{1}{2}g^{\prime\prime}(\zeta_s)\left(\zeta-\zeta_s\right)^2\right]}d\zeta
	=\sqrt{\frac{2\pi}{\left|g^{\prime\prime}(\zeta_s)\right|}}\exp{\left(i\frac{\pi}{4}\varepsilon\right)}.
	\label{firstpart}
\end{equation}
The contributions from the two exterior intervals can be estimated using the Sommerfeld approximation:
\begin{equation}
	\begin{aligned}
		\int_{-\infty}^{\zeta_1}&\exp{\left[i\frac{1}{2}g^{\prime\prime}(\zeta_s)\left(\zeta-\zeta_s\right)^2\right]}d\zeta
		\approx \frac{\exp{\left[(i/2)g^{\prime\prime}(\zeta_s)(\zeta_1-\zeta_s)^2\right]}}{ig^{\prime\prime}(\zeta_s)(\zeta_1-\zeta_s)},\\
		\int_{\zeta_2}^{\infty}&\exp{\left[i\frac{1}{2}g^{\prime\prime}(\zeta_s)\left(\zeta-\zeta_s\right)^2\right]}d\zeta
		\approx \frac{\exp{\left[(i/2)g^{\prime\prime}(\zeta_s)(\zeta_2-\zeta_s)^2\right]}}{ig^{\prime\prime}(\zeta_s)(\zeta_s-\zeta_2)}.
		\label{extertwo}
	\end{aligned}
\end{equation}
If the stationary point is sufficiently far from both endpoints, such that $\left|\zeta_1-\zeta_s\right|$ and $\left|\zeta_2-\zeta_s\right|\gg1/\sqrt{\left|g^{\prime\prime}(\zeta_s)\right|}$, the contributions from the two exterior intervals are small compared with the leading contribution from the full-line integral and can therefore be neglected. Substituting Equation (\ref{firstpart}) into Equation (\ref{staphaappro}), we recover Equation (\ref{spa}).

If one of the endpoints is close to the stationary point, say $\left|\zeta_1-\zeta_s\right|\lesssim1/\sqrt{\left|g^{\prime\prime}(\zeta_s)\right|}$, while $\left|\zeta_2-\zeta_s\right|\gg1/\sqrt{\left|g^{\prime\prime}(\zeta_s)\right|}$ still holds, then Equation (\ref{spa}) may no longer be a valid approximation. In this case, we can decompose the integral on the right-hand side of Equation (\ref{staphaappro}) into three parts: the integral over $(\zeta_1,\zeta_s)$, the integral over $(\zeta_s,\infty)$, and minus the integral over $(\zeta_2,\infty)$. The first two integrals can be evaluated as follows:
\begin{equation}
	\begin{aligned}
		\int_{\zeta_1}^{\zeta_s}&\exp{\left[i\frac{1}{2}g^{\prime\prime}(\zeta_s)\left(\zeta-\zeta_s\right)^2\right]}d\zeta
		=\sqrt{\frac{\pi}{\left|g^{\prime\prime}(\zeta_s)\right|}}\text{Fresnel}\left[\varepsilon\sqrt{\frac{\left|g^{\prime\prime}(\zeta_s)\right|}{\pi}}\left(\zeta_s-\zeta_1\right)\right],\\
		\int_{\zeta_s}^{\infty}&\exp{\left[i\frac{1}{2}g^{\prime\prime}(\zeta_s)\left(\zeta-\zeta_s\right)^2\right]}d\zeta
		=\frac{1}{2}\sqrt{\frac{2\pi}{\left|g^{\prime\prime}(\zeta_s)\right|}}\exp{\left(i\frac{\pi}{4}\varepsilon\right)},
	\end{aligned}
\end{equation}
where the Fresnel function is defined as
\begin{equation}
	\text{Fresnel}(\alpha)\equiv\int_0^\alpha\exp{\left(i\frac{\pi}{2}\gamma^2\right)}d\gamma.
\end{equation}
As demonstrated above, the third integral is negligible compared with the second one. Therefore, the final result of Equation (\ref{staphaappro}) can be approximated as
\begin{equation}
	\int_{\zeta_1}^{\zeta_2}f(\zeta)\exp{\left[ig(\zeta)\right]}d\zeta\approx f(\zeta_s)\exp{\left[ig(\zeta_s)\right]}\sqrt{\frac{\pi}{\left|g^{\prime\prime}(\zeta_s)\right|}}
	\left\{\frac{1}{\sqrt{2}}\exp{\left(i\frac{\pi}{4}\varepsilon\right)}+\text{Fresnel}\left[\varepsilon\sqrt{\frac{\left|g^{\prime\prime}(\zeta_s)\right|}{\pi}}\left(\zeta_s-\zeta_1\right)\right]\right\}.
	\label{endpoint}
\end{equation}

\section{Gravitational  Lensing by a Compact Object}\label{comob}

In this appendix, we replace the planet with a compact object that forms a binary system with the FRB source. In this scenario, the gravitational term in the diffraction integral becomes important. To solve Equation (\ref{diffgravles}), we first let $f(\tilde{r})=\tilde{r}J_0(\tilde{a}\tilde{r})$ and $g(\tilde{r})=\tilde{r}^2/2-\tilde{R}_E^2\ln{\tilde{r}}$. The stationary point of $g(\tilde{r})$, determined by $g^\prime(\tilde{r})=0$, is located at $\tilde{r}=\tilde{R}_E$. For a compact object such as a neutron star, we have
\begin{equation}
	\frac{\tilde{R}_E}{\tilde{R}}\approx3.5\times10^3\left(\frac{m}{1.4M_\odot}\right)^{1/2}\left(\frac{D}{\text{AU}}\right)^{1/2}\left(\frac{R}{10^6\text{ cm}}\right)^{-1}\gg1.
\end{equation}
Therefore, Equation (\ref{somcon}) cannot be applied directly. Instead, we must adopt the stationary phase approximation given by Equation (\ref{spa}). In addition to requiring that the stationary point $g^\prime(\tilde{r})=0$ lie within the integration domain, the validity of this approximation also requires that Equation (\ref{staphacon}) be satisfied. Substituting the above expressions for $f$ and $g$, we can rewrite Equation (\ref{staphacon}) as: $|1/\tilde{R}_E-\tilde{a}J_1(\tilde{a}\tilde{R}_E)/J_0(\tilde{a}\tilde{R}_E)|\ll1/\sqrt{2}$. Since $\tilde{R}_E\approx4.2\times10^2(M/1.4M_\odot)^{1/2}(\nu/\text{GHz})^{1/2}\gg1$, we need $\tilde{a}\ll1$. Substituting Equation (\ref{diffgravles}) into (\ref{spa}), we obtain the amplification
\begin{equation}
	F\approx\pi\tilde{R}_E^2 J_0\left(\tilde{a}\tilde{R}_E\right)^2\approx\frac{\tilde{R}_E}{\tilde{a}}\left[1+\sin{\left(2\tilde{a}\tilde{R}_E\right)}\right].
\end{equation}
Note that the second equality is valid when $\tilde{a}\gtrsim1/\tilde{R}_E$. This yields the fringe spacing and frequency-averaged intensity:
\begin{equation}
	\Delta\nu=\frac{cD}{2aR_E},\quad \left<F\right>_\nu=\frac{R_E}{a},\quad\text{when}\ \  \frac{r_F^2}{R_E}\lesssim a\ll r_F.
	\label{gla}
\end{equation}
One can see that both the magnification and the fringe spacing are now governed by the Einstein radius, $R_E\approx3.5\times10^9\text{ cm }(m/1.4M_\odot)^{1/2}(D/\mathrm{AU})^{1/2}$, rather than by the physical radius of the occulter.

For the case of $\tilde{a}\gtrsim1/\tilde{R}$, where the normalized radius $\tilde{R}\approx0.1(R/10^6\text{ cm})(\nu/\text{GHz})^{1/2}(D/\text{AU})^{-1/2}$, we have $\tilde{a}\tilde{r}>\tilde{a}\tilde{R}\gtrsim1$. In this regime, we can directly apply the result of Equation (\ref{splittwo}). The main difference is that the stationary phase approximation given by Equation (\ref{spa}) is applied to both components, $\psi_1/\psi_0$ and $\psi_2/\psi_0$. We give the final result:
\begin{equation}
	\begin{aligned}
		&F=F_1+F_2+2\sqrt{F_1 F_2} \cos{\left[\Phi_1(\tilde{r}_{1})-\Phi_2(\tilde{r}_{2})\right]},\\
		&F_1=\frac{\tilde{r}_{1}}{\tilde{a}}\left(1+\frac{\tilde{R}_E^2}{\tilde{r}_{1}^2}\right)^{-1},\quad  F_2=\frac{\tilde{r}_{2}}{\tilde{a}}\left(1+\frac{\tilde{R}_E^2}{\tilde{r}_{2}^2}\right)^{-1},\\
		&\tilde{r}_{1}=\frac{1}{2}\left(\sqrt{\tilde{a}^2+4\tilde{R}_E^2}-\tilde{a}\right),\quad\tilde{r}_{2}=\frac{1}{2}\left(\sqrt{\tilde{a}^2+4\tilde{R}_E^2}+\tilde{a}\right),
		\label{gralenimage}
	\end{aligned}
\end{equation}
where $\tilde{r}_{1}$ and $\tilde{r}_{2}$ are the positive roots of $\Phi_1^\prime(\tilde{r}_{1})=0$ and $\Phi_2^\prime(\tilde{r}_{2})=0$, respectively. They correspond to the two images created by the gravitational lensing. The validity of Equation (\ref{gralenimage}) further requires
\begin{equation}
	\tilde{r}_1-\tilde{R}\gg\frac{1}{\sqrt{\Phi_1^{\prime\prime}(\tilde{r}_1)}},\quad  \tilde{r}_2-\tilde{R}\gg\frac{1}{\sqrt{\Phi_2^{\prime\prime}(\tilde{r}_2)}}.
\end{equation}
The second condition is readily satisfied, whereas the first condition requires $\tilde{a}\ll(\tilde{R}_E^2-\tilde{R}_E)/\tilde{R}\sim10^6$. The magnification can be further written as
\begin{equation}
	F=\frac{\tilde{a}^2+2\tilde{R}_E^2}{\tilde{a}\sqrt{\tilde{a}^2+4\tilde{R}_E^2}}+\frac{2\tilde{R}_E^2}{\tilde{a}\sqrt{\tilde{a}^2+4\tilde{R}_E^2}}\sin{\left[\frac{1}{2}\tilde{a}\sqrt{\tilde{a}^2+4\tilde{R}_E^2}+2\tilde{R}_E^2\ln{\left(\frac{\tilde{a}+\sqrt{\tilde{a}^2+4\tilde{R}_E^2}}{2\tilde{R}_E}\right)}\right]}.
\end{equation}
We therefore obtain the fringe spacing and frequency-averaged magnification:
\begin{equation}
	\Delta\nu=cD\left[\frac{1}{2}a\sqrt{a^2+4R_E^2}+2R_E^2\ln{\left(\frac{a+\sqrt{a^2+4R_E^2}}{2R_E}\right)}\right]^{-1},\quad
	\left<F\right>_\nu=\frac{a^2+2R_E^2}{a\sqrt{a^2+4R_E^2}},\quad\text{when}\ \ \frac{r_F^2}{R}\lesssim a\ll\frac{(R_E-r_F)R_E}{R}.
\end{equation}

An especially simple case occurs in the limit $\tilde{a}\ll\tilde{R}_E$ (i.e., $a\ll R_E$), where the magnification reduces to
\begin{equation}
	F\approx \frac{\tilde{R}_E}{\tilde{a}}+\frac{\tilde{R}_E}{\tilde{a}}\sin{\left(2\tilde{a}\tilde{R}_E\right)}.
\end{equation}
Consequently, the fringe spacing and frequency-averaged magnification become
\begin{equation}
	\Delta\nu=\frac{cD}{2aR_E},\quad \left<F\right>_\nu=\frac{R_E}{a},\quad\text{when}\ \ \frac{r_F^2}{R}\lesssim a\ll R_E.
\end{equation}
These expressions are identical to those obtained in Equation (\ref{gla}). When $\tilde{a}$ is comparable to $\tilde{R}_E$, the fractional fringe spacing becomes $\Delta\nu/\nu\sim10^{-5}$. For larger values of $\tilde{a}$, the two images become temporally separated and form two sub-pulses, with no spectral fringes appearing in the spectrum.  For the parameter regimes considered here, gravitational lensing by a compact object can produce substantially different amplification factors from those associated with planetary diffraction.

\bibliography{DSF}
\bibliographystyle{aasjournalv7}

\end{document}